\documentclass[cameraready]{Interspeech}

\title{Improving Model Expressivity and Speaker Matching in \texorpdfstring{\\}{}Low-Latency Voice Conversion}

\author[affiliation={1,2}, orcid=0009-0003-7729-7324, correspondingauthor]{Anders R.}{Bargum}
\author[affiliation={2}]{Simon}{Lajboschitz}
\author[affiliation={3}, orcid=0000-0001-6971-1132]{Stefania}{Serafin}
\author[affiliation={1}, orcid=0000-0003-0750-1919]{Cumhur}{Erkut}

\address{
    $^1$ Aalborg University, Copenhagen, Denmark \\
    $^2$ Khora \& Heka VR, Copenhagen, Denmark \\
    $^3$ Technical University of Denmark, Ballerup, Denmark
}

\email{arba@create.aau.dk, simon@khora.dk, stefse@dtu.dk, cer@create.aau.dk}


\usepackage{multirow}

\begin{document}

\maketitle

\begin{abstract}
Real-time voice conversion systems struggle to achieve high speaker similarity in zero-shot scenarios, especially under lightweight computational constraints. This challenge stems from a lack of model expressivity and the difficulty of capturing comprehensive speaker-relevant information within the strict latency requirements. We propose a real-time voice conversion framework that addresses this limitation by adding lost prosody explicitly through an excitation signal and by fusing complementary information into the conventional global speaker embeddings. To ensure robust feature disentanglement, we furthermore employ an encoder-specific information perturbation strategy during training. Our approach maintains causal inference requirements and preserves prosodic and linguistic content while operating under low-latency constraints. Experimental evaluations demonstrate improvements in speaker-matching metrics over state-of-the-art real-time baselines.
\end{abstract}

\section{Introduction} \label{sec:intro}

Voice conversion (VC) systems aim to modify speaker identity while preserving linguistic content, requiring the disentanglement of speaker-specific traits from phonetic and prosodic information. For low-latency VC models, such factorization is particularly advantageous: by explicitly separating speech components, architectural bottlenecks and low-capacity sub-networks can be constrained to encode only their designated factors. This reduces representational redundancy and enables resynthesis under real-time and memory constraints \cite{bargum}.

However, advances in large language models (LLMs) and self-supervised learning (SSL) have enabled representations that unify acoustic and linguistic information \cite{hsu2021hubert, xlsr, wavlm}. Consequently, SSL-based features have largely replaced traditional VC encoders and disentanglement methods built on automatic speech recognition (ASR) and automatic speaker verification (ASV). Particularly, many modern VC pipelines utilize content and speaker embeddings derived from intermediate SSL representations or their discretized variants \cite{nansy, adaptvc, stablevc, van_niekerk_comparison_2022}. Although SSL-based models offer performance advantages in VC, their non-causal nature and computational complexity pose challenges for real-time deployment. StreamVC \cite{streamvc} addresses this through knowledge distillation, using a causal encoder to approximate HuBERT units. In contrast, RT-VC \cite{rtvc} employs articulatory synthesis with a differentiable digital signal processing (DDSP)-based synthesizer and a frozen WavLM CNN feature extractor as its speaker encoder. While both systems enable real-time VC, they exhibit lower speaker similarity than non-real-time approaches. We identify two contributing factors: (1) Lightweight architectures lack the capacity to encode comprehensive speaker-specific characteristics beyond static global embeddings. (2) Content representations based on discrete units or articulatory synthesis discard prosodic information, creating a representational gap where time-varying speaker features must be recovered elsewhere in the pipeline.

This paper addresses the inherent trade-off between latency, expressivity, and speaker similarity in real-time VC. First, to compensate for the degraded prosodic information in the content embeddings, we explicitly inject an excitation signal, increasing the effective model capacity without adding significant architectural overhead. Second, inspired by the pipelines in \cite{choi2022nansy} and \cite{pflow-vc}, we model speaker identity as conditioned on both content and prosody. Concretely, we introduce a lightweight complementary speaker encoder alongside a global speaker embedding to capture residual speaker characteristics, which are retrieved by fusing speaker, content, and prosody information using causal multi-head attention (MHA). Finally, we encourage disentanglement between speaker and content representations by applying factor-specific perturbations during training. The paper is organized as follows: Section~\ref{sec:method} describes the proposed pipeline, Section~\ref{sec:experiment} presents training and evaluation details, and Section~\ref{sec:results} presents and discusses the results. The main contributions are:

\begin{itemize}
    \item A VC framework with improved zero-shot performance at low operational latency.
    \item An excitation signal injection to restore prosody information lost in parallel embeddings.
    \item A complementary speaker encoder capturing time-varying and time-invariant characteristics beyond static global embeddings under real-time constraints.
    \item An encoder-specific training perturbation strategy enhancing feature disentanglement via targeted input manipulation.
\end{itemize}

\begin{figure*}[h]
\centering
\includegraphics[width=0.85\linewidth]{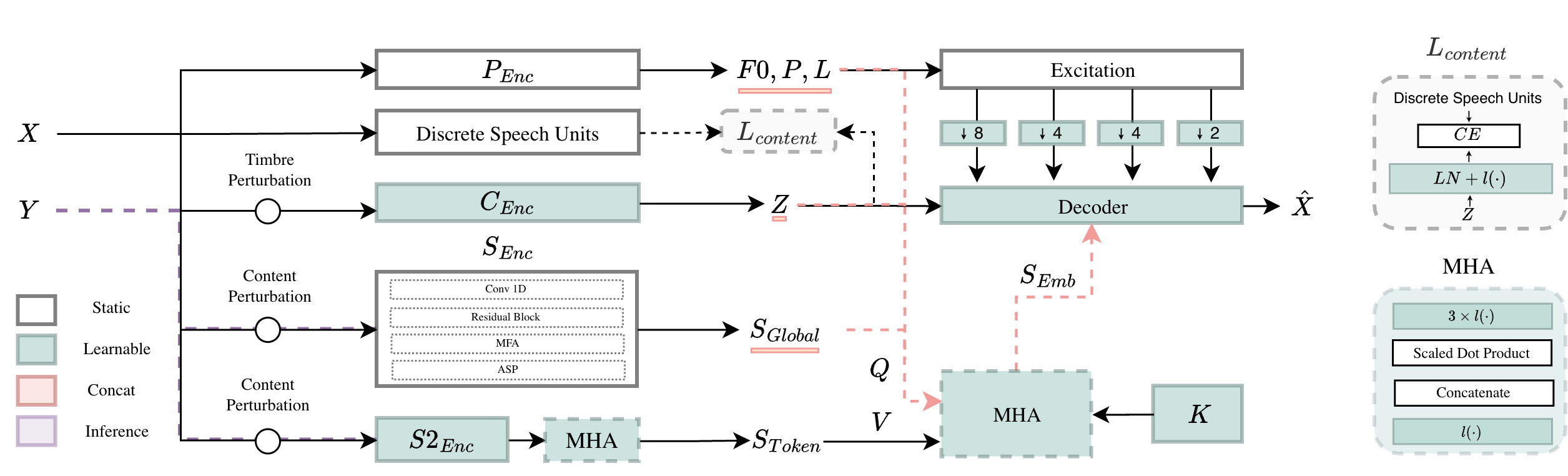}
\caption{Proposed model pipeline. $X$ denotes the input, $\hat{X}$ is the reconstruction and $Y$ denotes the target sample used during inference. $LN$ denotes layer normalization, $l(\cdot)$ denotes linear projection and $CE$ denotes categorical cross entropy. }
\label{fig:pipeline}
\end{figure*}

\section{Method}\label{sec:method}
We exhibit a parallel encoder-decoder architecture as illustrated in Fig. \ref{fig:pipeline}. All sub-networks follow the traditional architectures of neural audio codecs \cite{zeghidour2021soundstream, descript}, i.e., blocks of dilated, residual, 1D convolutions (CNNs) used for compression or up-sampling.

\subsection{Content Encoder \& Decoder}

The content encoder $C_{Enc}$ consists of 4 CNN downsampling blocks with hidden dimensions $C=[512, 256, 128, 64]$ and downsampling ratios of $R=[8, 4, 4, 2]$. As shown in Fig. \ref{fig:pipeline}, the content encoder is trained to extract linguistically relevant representations through knowledge distillation. This is done by predicting 100 discrete (soft) speech units derived from a pretrained HuBERT model,\footnote{https://github.com/bshall/hubert} following the training procedures in \cite{van_niekerk_comparison_2022, streamvc}. The decoder is a mirrored version of the content encoder, with snake activations inserted from \cite{lee2023bigvganuniversalneuralvocoder}. It takes the content embedding $Z$ concatenated with the speaker embedding $S_{Emb}$ as input. Between each residual convolutional block, we inject a downsampled version of the excitation signal to compensate for prosodic information not captured by the content embedding.

\subsection{Prosody Encoder}
We provide prosody explicitly through an excitation signal based on fundamental frequency $F_0$, periodicity $P$, voiced/unvoiced flags $V/U_v$, and loudness $L$. While all these features could be extracted using digital signal processing, we estimate them using a prosody encoder $P_{Enc}$. $P_{Enc}$ follows a similar architecture as $C_{Enc}$, with reduced dimensions $C=[128, 64, 32, 16]$ for faster inference. From the prosody features we create a sinusoid-plus-noise excitation signal $E[n]$:
\begin{equation} \label{eq_ex}
E[n] = 
\begin{cases} 
L(P \eta[n]), & \text{if } f_0[n] = 0, \\
L(U_v(\sin(\phi[n]))), & \text{otherwise},
\end{cases}
\end{equation}
\begin{equation}
\phi[n] = 2\pi \sum_{m=0}^{n} \frac{f_0[m]}{f_s} + \phi_0,
\end{equation}
\noindent where \( f_s \) is the sampling rate, $\eta \sim \mathcal{N}(0, 1)$ is Gaussian noise with zero mean and unit variance and \( \phi_0 \) is the initial phase. During inference, we transfer input pitch to the target register:
\begin{equation}
f0_{scaled} = f0 \cdot \frac{\mu_{tg}}{\mu_{in}},
\end{equation}

\noindent where $\mu_{tg}$ is the target speaker's mean pitch and $\mu_{in}$ is the source speaker's mean pitch. We use the pitch training strategy from \cite{penn} and train the prosody encoder similar to \cite{bargum_masuda}.

\subsection{Speaker Encoder} We create a speaker encoder $S_{Enc}$ pretrained on the VoxCeleb dataset \cite{voxceleb} as described in \cite{voxceleb_training}. It consists of 3 causal convolutional downsampling blocks of dimensions $C=[128, 256, 256]$, with downsampling ratios of $R=[4, 4, 2]$ and multi-layer feature aggregation (MFA). Attentive statistics pooling (ASP) is finally used to combine the remaining time frames into a 256-dimensional speaker embedding $S_{Global}$. 

\subsection{Complementary Speaker Encoder}
As noted in \cite{choi2022nansy}, speaker timbre is not strictly static but varies with time-dependent factors such as linguistic context and pitch. Under the causal and low-complexity constraints required for real-time VC, encoding such cues into a single global speaker embedding is challenging. At the same time, auxiliary representations may lack sufficient capacity to compensate for it. For example, if the content embedding is limited to linguistic information, prosodic features like speaking style and pitch range must be inferred solely from the speaker embedding, which may be missing for low capacity models.

To address this, we propose a synergistic combination that fuses global speaker embeddings with dynamic, time-varying features. More specifically, we introduce a complementary speaker encoder, $S_{2_{Enc}}$, which extracts time-varying acoustic features that the model may inadequately represent. We employ a similar architecture to $P_{Enc}$ and use MHA to tokenize the output, forming speaker tokens $S_{Token}$. These tokens are then fused with time-varying features and $S_{Global}$ via a causal cross-attention mechanism, yielding a task-specific speaker representation $S_{Emb}$. Specifically, we use $S_{Token}$ as values $V$, the concatenation $[Z \,; F_0 \,; A_p \,; L]$ as the query $Q$, and 50 trainable latent vectors as keys $K$. Although time-varying, attention-based embeddings have been explored in prior work \cite{choi2022nansy, aes_aimla, pflow-vc, chen25d_interspeech, quamer2026tvtsyn}, such works rely on non-causal or higher-latency architectures. Instead, we demonstrate that effective speaker–content–prosody fusion can be achieved with only two MHA blocks, explicitly designed for strict real-time operation via causal masking. Despite operating under streaming constraints, this minimal encoder and attention stack proves sufficient to model extra identity cues. It adds only $\approx$ 1.7M parameters, preserving the lightweight architecture required for real-time deployment.

\subsection{Information Perturbation}
Rather than relying solely on knowledge distillation, pretraining, or bottlenecks to achieve disentanglement, we directly manipulate the input data to force each encoder to learn its intended representation. We propose two strategies. First, we address the fact that content representations may retain speaker or prosodic information, stemming from inaccurate encoder approximations (due to reduced capacity) or from speaker traits that may still be embedded in the discrete teacher labels, as noted in \cite{qian2022contentvec}. To mitigate this, we disrupt speaker cues in the content encoder input through timbre perturbation, applying pitch-shifting (ps), noise addition (na), and parametric equalization (peq), yielding a modified input $\hat{x} = na(peq(ps(x)))$. We augment the audio with additive noise rather than environmental noise, allowing the model to learn more robust F0 estimation across all frequencies. Secondly, we prevent phonetic leakage into $S_{Global}$ and $S_{Token}$ through unit-based time-masking, encouraging the speaker encoders to capture traits independent of phonetic content. \cite{sisman_units} showed that masking time frames corresponding to specific discrete units improves intelligibility when extracting speaker information. Inspired by this finding, we apply the same masking strategy to the inputs of both the global and complementary speaker encoders.

\section{Experiment}\label{sec:experiment}
We adopt similar datasets and evaluation procedures as the state-of-the-art (SOTA) baselines \textit{StreamVC} \cite{streamvc} and \textit{RT-VC} \cite{rtvc}. Thus, the model is trained on all \textit{train} subsets of the LibriTTS dataset \cite{LibriTTS}, which contain 555 hours of speech from 2311 speakers. For the zero-shot conversion evaluation, we retrieve the same 377 unseen source utterances in the LibriTTS \textit{test-clean} subset. Similarly, we select the same 6 unseen target speakers (3 male and 3 female) from the VCTK dataset. Lastly, we perform an ablation analysis to highlight the improvements of the proposed methods. The ablations consist of the proposed model without perturbation (\textit{w.o perturbation}), as well as the model conditioned only on the static global embedding.

\subsection{Training Details}
The model is trained using a combination of losses from \cite{zeghidour2021soundstream, descript}; a multi-resolution, mel-spectrogram loss $\mathcal{L}_{mel}$, an adversarial (GAN) loss $\mathcal{L}_{adv}$ and a feature loss $\mathcal{L}_{feat}$. We additionally add the cross-entropy-based content loss $\mathcal{L}_{C}$:
\begin{equation}
    \mathcal{L} = \alpha\mathcal{L}_{mel} + \mathcal{L}_{adv} + \beta\mathcal{L}_{feat} + \mathcal{L}_{C},
\end{equation}

\noindent where $\alpha$ and $\beta$ are loss weights of $12.0$ and $2.0$ respectively. We train the model at 16kHz for 800k steps, with a batch size of 32, using the AdamW optimizer and a learning rate of 2e-4 for both the model and the discriminators. For the MHA blocks, we use 8 heads with a hidden dimension of 128. During training, we apply the perturbations listed in Table \ref{tab:perturb}.

\begin{table}[t]
\centering
    \footnotesize
    \caption{Parameter Ranges for the Perturbation Processes.}
\begin{tabular}{l c c p{2.3cm}}
        \toprule
        \textbf{Type} &
        \textbf{Parameter} &
        \textbf{Range} &
        \textbf{Description}\\
        \midrule
        Pitch-Shift & $\Delta F0$ (st) & $\pm6$ & Random shift applied per utterance. \\
        \midrule
        Additive Noise & SNR (dB) & 10 - 25 & Randomly chosen coloured noise. \\
        \midrule
        Parametric EQ & Gain (dB) & $\pm15$ & 3-band EQ with centers (100Hz–3kHz). \\
        \midrule
        Time-Masking & Units (\%) & 25 & Unit-classes chosen at frame level. \\
        \bottomrule
    \end{tabular}
    \label{tab:perturb}
\end{table}

\subsection{Metrics}
The conversions are evaluated across intelligibility, speaker similarity, and $F0$ consistency. Intelligibility is assessed via WER and CER, using the HuBERT-Large ASR model\footnote{https://huggingface.co/facebook/hubert-large-ls960-ft} against normalized ground-truth transcriptions. Speaker similarity is measured using cosine similarity (SECS) between processed and target speaker embeddings from Resemblyzer\footnote{https://github.com/resemble-ai/Resemblyzer}. Prosody is evaluated via Pearson correlation coefficient (PCC) between 
input and converted $F0$ contours. Due to the limited number of publicly available baseline samples, we conduct a constrained 5-scale MOS listening test restricted to the 6 shared examples available across all models. To reduce fatigue and isolate perceptual dimensions, quality (Q-MOS) and speaker similarity (S-MOS) were assessed separately 
from naturalness (N-MOS), where naturalness specifically targets human-likeness independent of audio quality. Two independent groups of 20 participants were recruited via Prolific and convenience sampling (total $n=40$), yielding 120 ratings per condition. Full listener 
instructions are provided in the Appendix.

\section{Results}\label{sec:results}

We present the evaluation results in Tables \ref{tab:results1} and \ref{tab:subjective_latency}. Statistical significance is analyzed and reported when relevant using the Kruskal-Wallis H-test, followed by post-hoc pairwise comparisons with the Bonferroni-corrected Dunn's test.

\begin{table}[h]
    \centering
    \footnotesize
    \caption{Objective metrics for the test conversions. Ablation models are illustrated in italic. The objective scores for the baseline models are retrieved from their published works.}
    \label{tab:results1}
    \renewcommand{\arraystretch}{1.12}
    \setlength{\tabcolsep}{5.5pt}
    \begin{tabular}{l cc c c}
        \toprule
        \multirow{2}{*}{}
        & \multicolumn{2}{c}{\textbf{Intelligibility}} 
        & \multicolumn{1}{c}{\textbf{Speaker}} 
        & \multicolumn{1}{c}{\textit{F0} \textbf{Sim}} \\
        \cmidrule(lr){2-3} \cmidrule(lr){4-4} \cmidrule(lr){5-5}
        & \textbf{WER $\downarrow$} & \textbf{CER $\downarrow$} 
          & \textbf{SECS $\uparrow$}
          & \textbf{PCC $\uparrow$} \\
        \midrule
        Target & - & - & 88.30\% & - \\
        Source & 4.49\% & 1.02\% & 60.37\% & 1.000 \\
        \midrule
        \textbf{RT-VC}
        & 6.69\% & 2.12\% & 76.65\% & 0.865 \\
        \textbf{StreamVC}
        & \textbf{6.22}\% & 2.17\% & 77.81\% & 0.842\\
        \textbf{Proposed}
        & 6.54\% & \textbf{2.03}\% & \textbf{80.83}\% & \textbf{0.885} \\
        \midrule
        \textit{Proposed w.o. perturb} & 4.92\% & 1.61\% & 77.61\% & 0.883 \\
        \textit{$S_{Global}$ w. perturb} & 6.54\% & 2.04\% & 75.36\% & 0.872 \\
        \textit{$S_{Global}$ w.o. perturb} & 5.30\% & 1.44\% & 70.64\% & 0.854 \\ 
        \bottomrule
    \end{tabular}
\end{table}

\begin{table}[h]
    \centering
    \footnotesize
    \caption{Subjective evaluation results with 95\% confidence intervals. Evaluation samples are retrieved from published works.}
    \label{tab:subjective_latency}
    \renewcommand{\arraystretch}{1.25}
    \setlength{\tabcolsep}{5.2pt}
    \begin{tabular}{lcccc}
        \toprule
        & \multicolumn{3}{c}{\textbf{Subjective}} 
        & \textbf{Latency} \\
        \cmidrule(lr){2-4}
        \cmidrule(lr){5-5}
        & \textbf{Q-MOS $\uparrow$} 
        & \textbf{N-MOS $\uparrow$} 
        & \textbf{S-MOS $\uparrow$} 
        & \textbf{CPU $\downarrow$} \\
        \midrule
        Source & 3.18$\pm$0.21 & 4.03$\pm$0.17 & 1.91$\pm$0.19 & - \\
        \midrule
        \textbf{RT-VC} & 3.36$\pm$0.21 & 3.16$\pm$0.24 & 2.96$\pm$0.23 & \textbf{61.4ms} \\
        \textbf{StreamVC} & \textbf{3.66}$\pm$0.18 & \textbf{3.67}$\pm$0.21 & 3.16$\pm$0.22 & 70.8ms \\
        \textbf{Proposed} & 3.60$\pm$0.18 & 3.44$\pm$0.21 & \textbf{3.25}$\pm$0.21 & 64.9ms \\
        \bottomrule
    \end{tabular}
\end{table}

\subsection{Objective Evaluation}
As illustrated in Table \ref{tab:results1}, the models demonstrate comparable levels of intelligibility. With respect to the WER metric, 
StreamVC achieves the best performance at $6.22\%$, whereas the proposed model attains superior CER at $2.03\%$. Notably, both ablation variants that exclude perturbation yield improved intelligibility, which we attribute to residual integration of content and acoustic information 
within the content latent, conversely diminishing speaker similarity through information leakage.

The objective metrics indicate improved speaker similarity for unseen target speakers, with the proposed model achieving a substantial increase 
in SECS ($80.83\%$), corresponding to improvements of $3.02\%$ and $4.18\%$ over StreamVC and RT-VC, respectively. The perturbation strategy yields consistent SECS gains of $3.22$ and $4.72$ percentage points in the full and $S_{Global}$-only variants respectively, confirming its effectiveness independent of the complementary encoder. More broadly, adding the complementary speaker encoder consistently outperforms the $S_{Global}$-only variant both with and without perturbations. Similar tendencies are seen for $F0$ similarity, which we attribute to the excitation signal and explicit disentanglement.

\begin{figure}[t]
\hspace*{-0.18cm}
\centerline{\includegraphics[width=1.02\columnwidth]{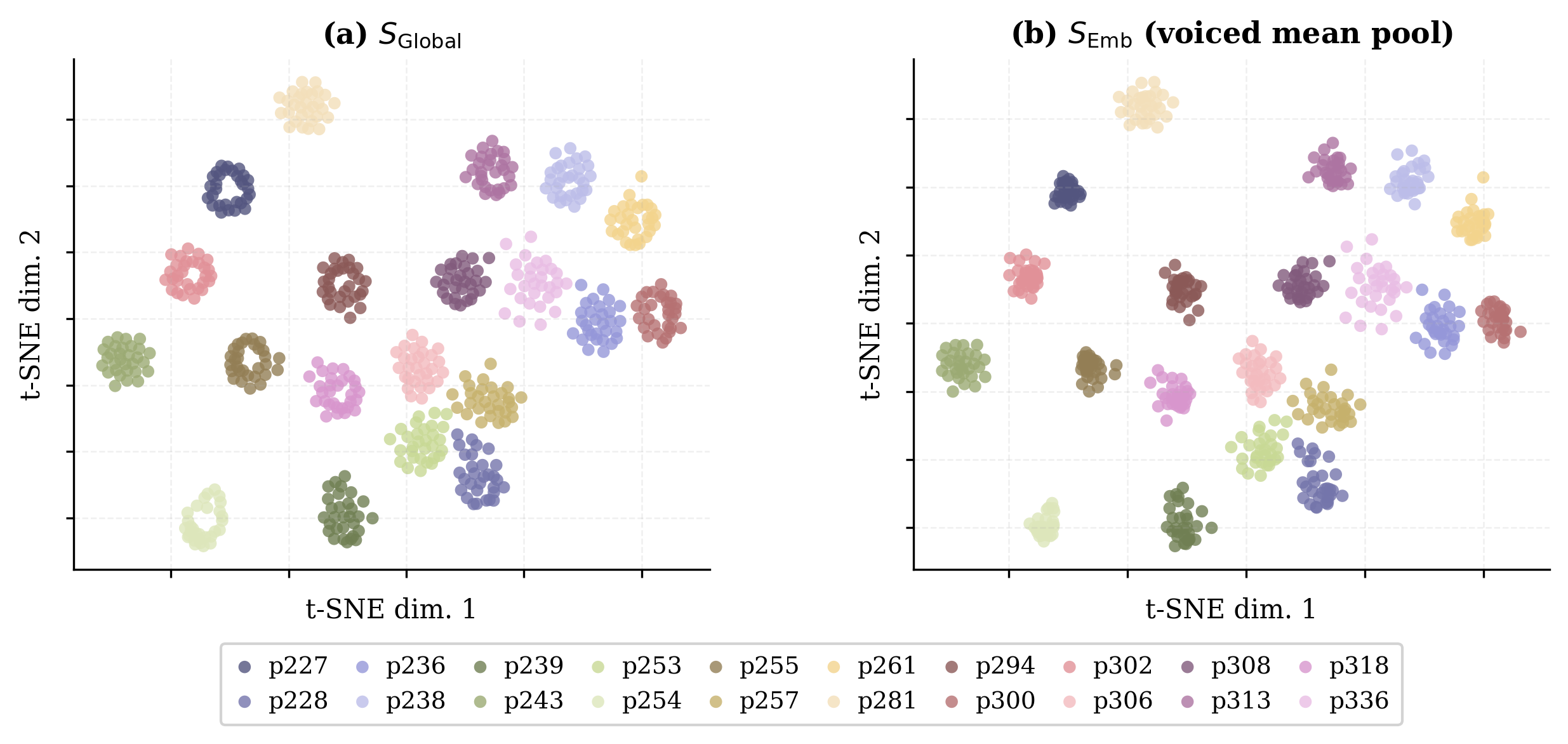}}
\caption{Visual comparison of the global speaker embeddings (a) and time-varying speaker embeddings (b).}
\label{fig:embeddings}
\end{figure}

\begin{figure}[t]
\hspace*{-0.15cm}
\centerline{\includegraphics[width=1.0\columnwidth]{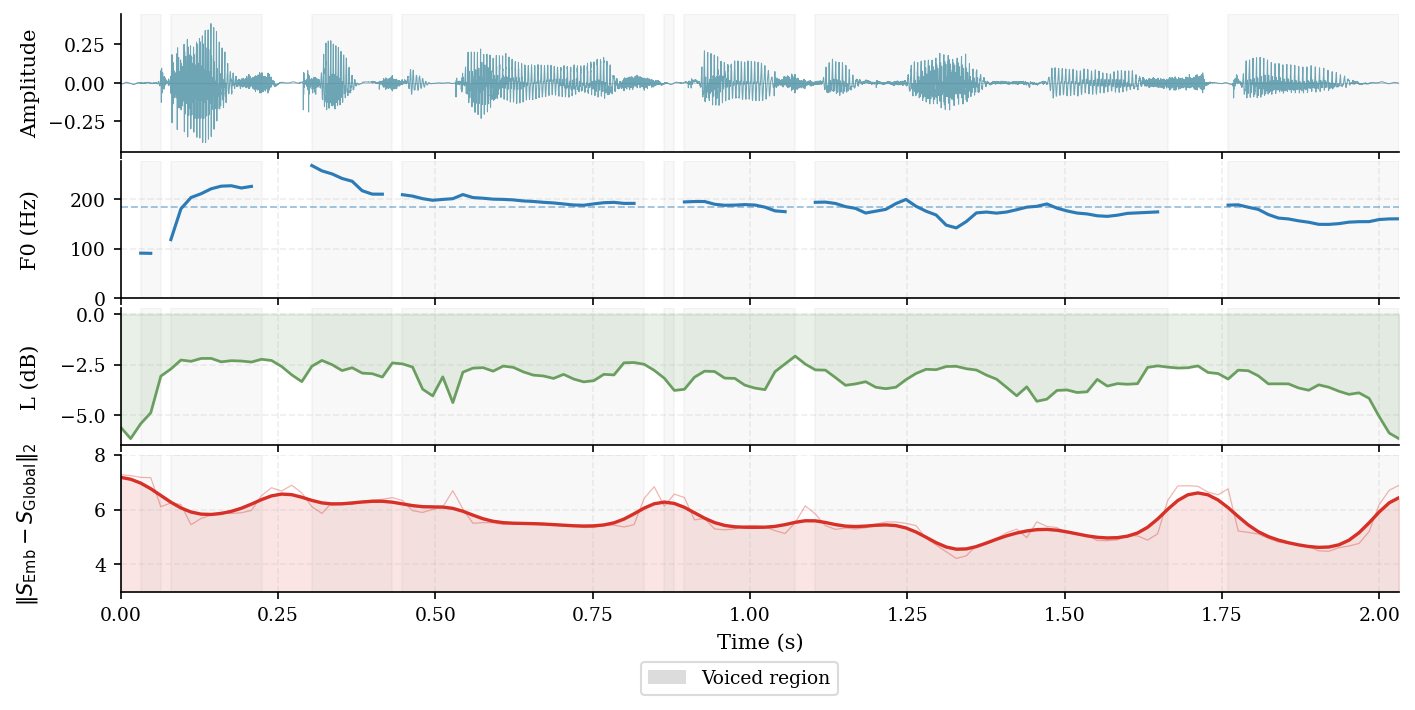}}
\caption{Example utterance: L2 divergence between $S_{Global}$ and $S_{Emb}$, relative to the speech features $F0$ and loudness $L$.}
\label{fig:l2norm}
\end{figure}

\subsection{Subjective Evaluation}
As shown in Table \ref{tab:subjective_latency}, the speaker-similarity patterns observed in the objective metrics are supported by human listeners. Our proposed model achieves the highest similarity ratings (mean = 3.25), followed by StreamVC (3.16) and RT-VC (2.96). However, no statistical significance can be proven. In terms of Q-MOS, StreamVC (3.66) is slightly better than the proposed model (3.60). Statistical analysis shows a significant difference $H(3) = 12.84, p = 0.005$ with a small effect size ($\epsilon^2=0.021$). Dunn's post hoc test reveals that StreamVC and the proposed model are rated significantly higher than the source (p = 0.01 and p = 0.037, respectively), with no other significant differences observed. StreamVC achieved the highest N-MOS among all models, with Dunn’s tests showing significant differences between the source (best) and all converted models. Moreover, StreamVC was rated significantly more natural than RT-VC ($p < 0.001$). We attribute StreamVC's advantage in naturalness to its more elaborate training procedure. Furthermore, its frame-level prosody conditioning may benefit naturalness through implicitly learned representations; however, this appears to come at the cost of SECS and F0 PCC. We note that all models adopt the ``quality'' of the target sample, as evidenced by lower Q-MOS scores for the source speech.

\subsection{Inference Latency}
We use a cached configuration for real-time usage \cite{caillon2022streamable}, avoiding multi-frame lookahead. With a 256-sample frame (16 ms at 16 kHz) and an average processing time of 48.9 ms per chunk on an Intel\textsuperscript{®} Xeon\textsuperscript{®} CPU, the total latency is 64.9 ms. We additionally calculate the real-time factor for a buffer of 2048 samples, yielding 1/RTF = 2.7 on the CPU and 11.05 on a TITAN X GPU. A demonstration is provided on the webpage.

\subsection{Visual Inspection}
Finally, we visualize global and fused embeddings using t-distributed Stochastic Neighbor Embeddings (t-SNE). Since $S_{Emb}$ is time-varying, we aggregate it into a single vector by mean-pooling over voiced frames. We sample 30 utterances from 20 unseen VCTK speakers for clarity. As shown in Fig. \ref{fig:embeddings}, the fused embeddings in panel (b) exhibit tighter intra-speaker clusters, suggesting that the complementary encoder captures additional speaker-discriminative characteristics beyond those encoded in the static global embedding. Additionally, we show an example of the time-varying divergence between $S_{Global}$ and $S_{Emb}$, measured with the L2 norm, in Fig. \ref{fig:l2norm} (chosen as it captures both directional and magnitude variation in the embeddings). As shown, $S_{Emb}$ fluctuates over time, keeping $S_{Global}$ as a reference point.

\section{Discussion}
While our results demonstrate significant improvements in speaker similarity, the enhanced performance does not prove the extraction of ``dynamic'' timbre information as characterized in related works \cite{nansy, pflow-vc}. This is evident in Fig. \ref{fig:l2norm}, which shows that even though $S_{Emb}$ clearly contains different information than $S_{Global}$, no exact relationship to speech events can be detected. Rather, our findings suggest that the complementary speaker encoder captures speech features that the model fails to represent, thereby increasing expressivity and creating a model better matched to the VC task. This interpretation aligns with the observation that discrete unit representations, while beneficial for disentanglement, inherently discard prosodic information, such as F0 and energy variations, which must be represented elsewhere. Thus, by explicitly incorporating prosodic features into the model, both as an excitation signal and a fused speaker embedding, our approach addresses the representational gap introduced by real-time architectural constraints. 

\section{Conclusion}\label{sec:conclusion}
This paper introduces a lightweight voice conversion model capable of real-time operation. Compared to baseline systems, our approach maintains intelligibility and audio quality while improving speaker matching in zero-shot scenarios. In particular, the combination of a complementary embedding, an excitation signal, and perturbation strategies yields measurable gains in speaker similarity metrics and pitch contour preservation. We attribute the improved performance to increased expressivity.

\section{Ethical Considerations}
We fully acknowledge the ethical concerns around real-time VC and do not condone any exploitation of this technology. To mitigate misuse, such as impersonation and privacy risks, we will only release code to reproduce the paper's results, provide a TorchScript export with fixed speaker targets, and a demo.

\section{Acknowledgments}
We thank all the participants for taking part in the listening study. Funding has been provided by the Innovationfund of Denmark, case no. 2052-00035B. Compute hours were granted by DeiC Interactive HPC, project number: DeiC-AAU-L1-432508, and DTU Computing Center (DCC) \url{https://doi.org/10.48714/DTU.HPC.0001}.

\section{Generative AI Use Disclosure}
This paper has been supported by the use of generative AI, specifically large language models LLMs, more specifically, Anthropic's Claude 4.5. The model was primarily utilized for grammatical refinement, polishing, and debugging during the implementation stage.

\section{Appendix: Listener Instructions}
Participants were asked to rate each recording on a 5-point likert scale across 
three perceptual dimensions: \textbf{Naturalness (N-MOS)} targeting
human-likeness: \textit{``How natural (i.e. human-sounding) is the 
recording?''} (5 = Completely natural, 1 = Completely unnatural). 
\textbf{Quality (Q-MOS)} targeting overall audio quality independent of 
naturalness: \textit{``Rate the audio quality of the source audio''} (5 = Excellent Quality, 1 = Bad Quality). \textbf{Similarity (S-MOS)} asked participants to rate how 
closely the converted voice matched a provided target speaker reference: \textit{``How similar does the source and reference speaker sound.''} (5 = Same Speaker, 1 = Not Similar) \footnote{Complementary audio examples: \url{https://improving-vc.github.io/}}.

\bibliographystyle{IEEEtran}
\bibliography{mybib}

\end{document}